\documentclass[11pt]{article}
\usepackage[margin=1in]{geometry}
\usepackage{amsmath,amssymb,amsthm,booktabs,array}
\usepackage[authoryear,round]{natbib}
\usepackage[hidelinks]{hyperref}
\newtheorem{assumption}{Assumption}
\newtheorem{proposition}{Proposition}

\newcommand{\E}{\mathbb E}
\newcommand{\Prb}{\mathbb P}
\newcommand{\ind}{\perp\!\!\!\perp}
\newcommand{\yl}{\underline y}
\newcommand{\yu}{\overline y}
\newcommand{\MTEd}{\operatorname{MTE}^{\Delta}}
\newcommand{\ATE}{\operatorname{ATE}}
\newcommand{\LIV}{\operatorname{LIV}}
\title{Analytical Average Treatment Effect Bounds with Outcome-Dependent Instruments}
\author{Santiago Acerenza\thanks{Universidad ORT Uruguay, Montevideo, Uruguay. Corresponding author: \texttt{acerenza@ort.edu.uy}} \and Ot\'avio Bartalotti\thanks{Monash University, Melbourne, Australia} \and Hannah Wich\thanks{Stephen F. Austin State University, Department of Economics and Finance, Nelson Rusche College of Business, Nacogdoches, TX, United States} \and Brent Kreider\thanks{Iowa State University, Department of Economics, Ames, IA, United States}}
\date{}
\begin{document}
\maketitle
\begin{abstract}
We study instruments that are independent of latent treatment resistance but remain associated with potential outcomes within resistance type. Known directional restrictions then yield outer bounds on the average treatment effect. With continuous variation, the treated and untreated local instrumental variable components bound diagonal marginal responses and hence the marginal treatment effect from above or below. With discrete variation, average potential outcomes are additionally assumed to move in a known direction with resistance, extending local response bounds to the full population. The analytical bounds are explicit and require neither copula specification nor functional set optimization; an optional refinement imposes all observed discrete outcome levels.
\end{abstract}
\medskip
\section{Introduction}
A valid instrumental variable affects the outcome only through treatment, is independent of latent treatment resistance and potential outcomes, and shifts treatment participation monotonically. Under these conditions, discrete propensity-score variation identifies local average treatment effects, while continuous variation identifies marginal treatment effects through the local instrumental variable (LIV) derivative \citep{ImbensAngrist1994,HeckmanVytlacil2005}.

In practice, exclusion or independence is often difficult to defend. Existing work relaxes exclusion through direct-effect, sensitivity, or principal-strata restrictions \citep{ConleyHansenRossi2012,FloresFloresLagunes2013}, and relaxes independence through correlation, monotone instrumental variable (MIV), or copula restrictions \citep{NevoRosen2012,ManskiPepper2000,BanKedagni2022,MourifieWan2025}. These approaches typically replace point identification with bounds.

Consider distance to college as an instrument for schooling \citep{Card1995,CarneiroHeckmanVytlacil2011}. Living near a college can raise attendance, but proximity may also be associated with stronger labor markets or household characteristics that raise potential earnings whether or not a person attends. We maintain independence between the instrument and latent resistance, $V\ind Z$, and no direct causal effect outside schooling, but allow the instrument to remain associated with potential outcomes within resistance type. Conditional-mean index sufficiency summarizes this association through
\[
\E[Y_d\mid V=v,Z=z]=m_d(v,P(z)).
\]
It requires instrument values generating the same propensity score to have the same conditional mean potential outcomes. The framework may also be applied conditional on observed covariates.

Our central restriction gives the instrument--outcome association a known direction. Average potential outcomes may increase or decrease with the propensity score, but in the same direction for every resistance type and treatment state. Unlike marginal MIV, this conditional MIV restriction rules out offsetting associations across resistance types. Because outcome independence fails, the LIV derivative combines the marginal treatment effect with this association. In the continuous case, its sign determines whether LIV bounds the marginal response from above or below. For discrete instruments, we additionally assume that average potential outcomes move in a known direction with resistance. This extrapolation restriction transports local-average bounds beyond the compliers; it is related to monotone treatment selection and monotone confounding \citep{ManskiPepper2000,VanderWeeleJiangChiba2014}, but does not follow from latent-index selection.

We derive average treatment effect (ATE) bounds for every combination of these directions. With continuous variation, the direction of the instrument--outcome association determines whether the treated and untreated LIV components yield an upper or lower ATE bound. With discrete variation, adjacent differences first bound local response averages; monotonicity in resistance then determines which latent types inherit those bounds. The closest benchmarks are \citet{MourifieWan2025}, whose sharp bounds use a more general vine-copula framework, and \citet{MogstadSantosTorgovitsky2018}, who assume an instrument-invariant MTE. Our bounds are not sharp, but use only observable derivatives or adjacent differences and allow potential outcomes to depend on the instrument. The Online Appendix contains proofs, computation, inference, a binary SNAP illustration, and detailed comparisons.
\section{Baseline framework}

We use a potential-outcome model with latent-index selection, bounded outcomes, and conditional-mean index sufficiency. Let $D\in\{0,1\}$ and $Y=DY_1+(1-D)Y_0$, and impose

\begin{assumption}[Selection and resistance exogeneity]\label{ass:sel}
$D=\mathbf 1\{V\leq P(Z)\}$, where $V\sim U[0,1]$, $V\ind Z$, and $P(Z)=\Prb(D=1\mid Z)$.
\end{assumption}

\begin{assumption}[Bounded outcomes]\label{ass:sup}
$Y_d\in[\yl,\yu]$ almost surely, where $-\infty<\yl<\yu<\infty$.
\end{assumption}

\begin{assumption}[Conditional-mean index sufficiency]\label{ass:index}
For $d\in\{0,1\}$, there is a measurable $m_d$ such that
\begin{equation}
\E[Y_d\mid V=v,Z=z]=m_d(v,P(z))
\label{eq:index}
\end{equation}
almost everywhere.
\end{assumption}

Assumption~\ref{ass:index} does not impose outcome independence because $m_d(v,p)$ may vary with $p$. It requires only that instrument values generating the same propensity score have the same conditional mean potential outcomes. Thus it is a re-indexing when $P(Z)$ is one-to-one, but a substantive restriction otherwise.

Define $\tau(v,p)=m_1(v,p)-m_0(v,p)$, the diagonal marginal treatment effect $\MTEd(p)=\tau(p,p)$, and
$H_1(p)=\E[YD\mid P=p]$ and $H_0(p)=\E[Y(1-D)\mid P=p]$. Whenever the derivative exists, let
\[
\LIV(p)=\frac{d}{dp}\E[Y\mid P=p]=H_1'(p)+H_0'(p).
\] 

\section{Continuous local instrumental variation}
We first consider continuously supported propensity-score variation. 
\begin{assumption}[Continuous full support]\label{ass:csupp}
For the population-ATE results with continuous variation, $\operatorname{supp}(P)=[0,1]$.
\end{assumption}
\begin{assumption}[Regularity]\label{ass:reg}
For each $d$, the function $m_d$ is jointly measurable, continuous in $v$ for every $p$, and absolutely continuous in $p$ for almost every $v$, with
\[
|\partial_p m_d(v,p)|\leq G_d(v)
\]
almost everywhere for an integrable $G_d$. The functions $H_1$ and $H_0$ are absolutely continuous.
\end{assumption}

\begin{assumption}[Known-direction conditional MIV]\label{ass:miv}
There is a known $s_p\in\{-1,+1\}$ such that, for every $(v,d)$ and $p'\geq p$,
\[
s_p\{m_d(v,p')-m_d(v,p)\}\geq0.
\]
\end{assumption}
Assumptions~\ref{ass:csupp} and \ref{ass:reg} provide support and regularity. Assumption~\ref{ass:miv} supplies the common directional restriction. Online Appendix~\ref{app:proofs} proves Propositions~\ref{prop:liv}--\ref{prop:ate}.

\begin{proposition}[Observable LIV decomposition]\label{prop:liv}
Under Assumptions~\ref{ass:sel}, \ref{ass:index}, and \ref{ass:reg}, on the interior of a continuously supported region of $P$,
\begin{align}
H_1'(p)&=m_1(p,p)+\int_0^p\partial_pm_1(v,p)\,dv,\label{eq:h1p}\\
H_0'(p)&=-m_0(p,p)+\int_p^1\partial_pm_0(v,p)\,dv.\label{eq:h0p}
\end{align}
Consequently,
\begin{equation}
\LIV(p)=\MTEd(p)
+\int_0^p\partial_pm_1(v,p)\,dv
+\int_p^1\partial_pm_0(v,p)\,dv.
\label{eq:liv-decomp}
\end{equation}
\end{proposition}

The decomposition becomes informative once the directional restriction is imposed. 
\begin{proposition}[Directional diagonal-MTE outer bound]\label{prop:mte}
Under Assumptions~\ref{ass:sel}, \ref{ass:sup}, \ref{ass:index}, \ref{ass:reg}, and \ref{ass:miv}, on the interior of a continuously supported region of $P$, define
\begin{align*}
L_1^{s_p}(p)&=\begin{cases}
\yl,&s_p=+1,\\
\max\{\yl,H_1'(p)\},&s_p=-1,
\end{cases}\\
U_1^{s_p}(p)&=\begin{cases}
\min\{\yu,H_1'(p)\},&s_p=+1,\\
\yu,&s_p=-1,
\end{cases}\\
L_0^{s_p}(p)&=\begin{cases}
\max\{\yl,-H_0'(p)\},&s_p=+1,\\
\yl,&s_p=-1,
\end{cases}\\
U_0^{s_p}(p)&=\begin{cases}
\yu,&s_p=+1,\\
\min\{\yu,-H_0'(p)\},&s_p=-1.
\end{cases}
\end{align*}
Then, almost everywhere,
\begin{equation}
\MTEd(p)\in
\left[
L_1^{s_p}(p)-U_0^{s_p}(p),
U_1^{s_p}(p)-L_0^{s_p}(p)
\right].
\label{eq:mtebound-general}
\end{equation}
Thus increasing conditional MIV tightens the upper endpoint, while decreasing conditional MIV tightens the lower endpoint.
\end{proposition}

\begin{proposition}[Directional population-ATE outer bound]\label{prop:ate}
Under Assumptions~\ref{ass:sel}, \ref{ass:sup}, \ref{ass:index}, \ref{ass:csupp}, \ref{ass:reg}, and \ref{ass:miv},
\begin{equation}
\ATE\in\begin{cases}[\yl-\yu,\overline{\ATE}^{+}],&s_p=+1,\\ [\underline{\ATE}^{-},\yu-\yl],&s_p=-1,\end{cases}
\label{eq:atebound-general}
\end{equation}
where
\begin{align}
\overline{\ATE}^{+}
={}&\int_0^1F_P(v)\{U_1^{+}(v)-\yl\}\,dv\nonumber\\
&+\int_0^1\{1-F_P(v)\}\{\yu-L_0^{+}(v)\}\,dv,
\label{eq:ate-upper-general}\\
\underline{\ATE}^{-}
={}&\int_0^1F_P(v)\{L_1^{-}(v)-\yu\}\,dv\nonumber\\
&+\int_0^1\{1-F_P(v)\}\{\yl-U_0^{-}(v)\}\,dv.
\label{eq:ate-lower-general}
\end{align}
These are analytical outer bounds; the opposite endpoint remains the support bound.
\end{proposition}

For example, when $s_p=+1$,
\[
U_1^{+}(p)=\min\{\yu,H_1'(p)\},
\qquad
L_0^{+}(p)=\max\{\yl,-H_0'(p)\},
\]
so the observable derivatives tighten the MTE and ATE from above. When $s_p=-1$, the same derivatives tighten them from below. Online Appendix~\ref{app:computable} gives directly computable representations and closed endpoint formulas when support truncations are inactive.

\section{Discrete local instrumental variation}
We now replace Assumption~\ref{ass:csupp} with ordered finite support $\mathcal P=\{p_1<\cdots<p_K\}$, with $\pi_\ell=\Pr(P=p_\ell)$ and $\Delta p_k=p_{k+1}-p_k$. Assumptions~\ref{ass:index} and \ref{ass:miv} continue to hold at the support points. The proof of the general result is in Online Appendix~\ref{app:proofs}. Define
\begin{align*}
R_{1k}&=\frac{H_1(p_{k+1})-H_1(p_k)}{\Delta p_k},\\
R_{0k}&=\frac{H_0(p_k)-H_0(p_{k+1})}{\Delta p_k}.
\end{align*}
The adjacent differences are the discrete counterparts of the treated and untreated LIV components. To state what they bound, let
\begin{align*}
A_{1k}&=\frac{1}{\Delta p_k}
\int_{p_k}^{p_{k+1}}m_1(v,p_{k+1})\,dv,\\
A_{0k}&=\frac{1}{\Delta p_k}
\int_{p_k}^{p_{k+1}}m_0(v,p_k)\,dv.
\end{align*}
The adjacent differences satisfy
\begin{equation}
s_p(A_{1k}-R_{1k})\leq0,
\qquad
s_p(A_{0k}-R_{0k})\geq0.
\label{eq:disc-local-general}
\end{equation}
Thus $s_p$ determines whether each adjacent moment difference is an upper or lower bound on the corresponding local response average.

\begin{assumption}[Known-direction mean dependence in resistance]\label{ass:direction-v}
There is a known $s_v\in\{-1,+1\}$ such that, for every $p_\ell$, treatment state $d$, and $v'\geq v$,
\[
s_v\{m_d(v',p_\ell)-m_d(v,p_\ell)\}\geq0.
\]
\end{assumption}
The case $s_v=+1$ is mean positive regression dependence; $s_v=-1$ is mean negative regression dependence. This is the assumption that transports the local-average inequalities in \eqref{eq:disc-local-general} to resistance types outside the marginal interval.

Define the applicable index sets
\begin{align*}
\mathcal K_1^{++}(v,p_\ell)&=\{k:v\leq p_k,\ p_\ell\leq p_{k+1}\},\\
\mathcal K_0^{++}(v,p_\ell)&=\{k:v\geq p_{k+1},\ p_\ell\geq p_k\},\\
\mathcal K_1^{+-}(v,p_\ell)&=\{k:v\geq p_{k+1},\ p_\ell\leq p_{k+1}\},\\
\mathcal K_0^{+-}(v,p_\ell)&=\{k:v\leq p_k,\ p_\ell\geq p_k\}.
\end{align*}
The remaining sign combinations satisfy $\mathcal K_d^{-+}=\mathcal K_d^{+-}$ and $\mathcal K_d^{--}=\mathcal K_d^{++}$. We use the conventions $\min\varnothing=+\infty$ and $\max\varnothing=-\infty$, so an empty index set leaves the corresponding outcome-support endpoint.

\begin{proposition}[Directional discrete-instrument ATE outer bound]\label{prop:disc-ate}
Under Assumptions~\ref{ass:sel}, \ref{ass:sup}, \ref{ass:index}, \ref{ass:miv}, and \ref{ass:direction-v}, with finite support $\mathcal P$, define, for $b\in\{-1,+1\}$,
\begin{align*}
\overline m_1^{+,b}(v,p_\ell)
&=\min\left\{\yu,
\min_{k\in\mathcal K_1^{+,b}(v,p_\ell)}R_{1k}\right\},\\
\underline m_0^{+,b}(v,p_\ell)
&=\max\left\{\yl,
\max_{k\in\mathcal K_0^{+,b}(v,p_\ell)}R_{0k}\right\},\\
\underline m_1^{-,b}(v,p_\ell)
&=\max\left\{\yl,
\max_{k\in\mathcal K_1^{-,b}(v,p_\ell)}R_{1k}\right\},\\
\overline m_0^{-,b}(v,p_\ell)
&=\min\left\{\yu,
\min_{k\in\mathcal K_0^{-,b}(v,p_\ell)}R_{0k}\right\}.
\end{align*}
Then
\begin{equation}
\ATE\in\begin{cases}
[\yl-\yu,\overline{\ATE}^{+,s_v}_D],&s_p=+1,\\
[\underline{\ATE}^{-,s_v}_D,\yu-\yl],&s_p=-1,
\end{cases}
\label{eq:disc-ate-general}
\end{equation}
where
\begin{align*}
\overline{\ATE}^{+,s_v}_D&=\sum_{\ell=1}^K\pi_\ell\int_0^1\{\overline m_1^{+,s_v}(v,p_\ell)-\underline m_0^{+,s_v}(v,p_\ell)\}\,dv,\\
\underline{\ATE}^{-,s_v}_D&=\sum_{\ell=1}^K\pi_\ell\int_0^1\{\underline m_1^{-,s_v}(v,p_\ell)-\overline m_0^{-,s_v}(v,p_\ell)\}\,dv.
\end{align*}
\end{proposition}

Proposition~\ref{prop:disc-ate} gives an explicit analytical region computed from adjacent differences and support. The observed levels yield a weakly tighter refinement. Let $\mathcal O_D=\{p_\ell,\pi_\ell,H_1(p_\ell),H_0(p_\ell):\ell=1,\ldots,K\}$ and let $\mathcal M_D(\mathcal O_D;s_p,s_v)$ contain measurable, integrable response surfaces satisfying bounded support, both directional restrictions, and, for every $\ell$,
\[
H_1(p_\ell)=\int_0^{p_\ell}m_1(v,p_\ell)\,dv,\qquad H_0(p_\ell)=\int_{p_\ell}^1m_0(v,p_\ell)\,dv.
\]
Define $Q_D(m)=\sum_{\ell=1}^K\pi_\ell\int_0^1\{m_1(v,p_\ell)-m_0(v,p_\ell)\}\,dv$.

\begin{proposition}[Level-enhanced refinement]\label{prop:disc-level}
Let
\[
L_D^L(s_p,s_v)=\inf_{m\in\mathcal M_D(\mathcal O_D;s_p,s_v)}Q_D(m),
\qquad
U_D^L(s_p,s_v)=\sup_{m\in\mathcal M_D(\mathcal O_D;s_p,s_v)}Q_D(m).
\]
Then
\[
\ATE\in[L_D^L(s_p,s_v),U_D^L(s_p,s_v)],
\]
and this interval is contained in the analytical interval in Proposition~\ref{prop:disc-ate}. Thus the exact level equations can only weakly tighten the discrete bounds.
\end{proposition}

The two directions determine the ATE endpoint and which resistance types inherit each local bound. For example, under increasing conditional MIV and mean PRD, $(s_p,s_v)=(+1,+1)$,
\[
\overline m_1^{+,+}(v,p_\ell)
=\min\left\{\yu,
\min_{\substack{k:\,v\leq p_k\\p_\ell\leq p_{k+1}}}R_{1k}\right\},
\]
\[
\underline m_0^{+,+}(v,p_\ell)
=\max\left\{\yl,
\max_{\substack{k:\,v\geq p_{k+1}\\p_\ell\geq p_k}}R_{0k}\right\},
\]
and the ATE result becomes
\begin{align}
\ATE&\in[\yl-\yu,\overline{\ATE}^{+,+}_D],\nonumber\\
\overline{\ATE}^{+,+}_D
&=\sum_{\ell=1}^K\pi_\ell\int_0^1
\{\overline m_1^{+,+}(v,p_\ell)-\underline m_0^{+,+}(v,p_\ell)\}\,dv.
\label{eq:disc-plus-plus}
\end{align}
Online Appendix~\ref{app:computable} gives finite-sum formulas. For binary support, Online Appendix~\ref{app:binary} reports all four cases and the exact reduction from the worst-case ATE endpoint.

\section{Discussion}
Local variation remains informative when the instrument is independent of resistance but associated with potential outcomes. Under known directions, LIV derivatives and adjacent differences yield analytical ATE outer bounds, while exact discrete levels weakly tighten them. The SNAP example illustrates the distinction, and conditional monotonicity extends the binary valid-IV ordering in \citet{ChenFloresFloresLagunes2018JHR} to outcome-dependent and ordered multivalued instruments.

\section*{Data availability}
No data were used for the research described in the article.
\section*{Funding}
This research did not receive any specific grant from funding agencies in the public, commercial, or not-for-profit sectors.
\section*{Declaration of competing interest}
The authors declare no competing interests.

\section*{Declaration of generative AI and AI-assisted technologies in the writing process}
During the preparation of this work, Microsoft Copilot was used to assist with language editing, manuscript organization, and LaTeX formatting. All AI-assisted output was reviewed and edited by the authors, who take full responsibility for the content of the manuscript.

\clearpage
\section*{Online Appendix}
\addcontentsline{toc}{section}{Online Appendix}
\setcounter{section}{0}
\setcounter{equation}{0}
\setcounter{proposition}{0}
\renewcommand{\thesection}{OA.\arabic{section}}
\renewcommand{\theequation}{OA.\arabic{equation}}
\renewcommand{\theproposition}{OA.\arabic{proposition}}
\renewcommand{\thesubsection}{\thesection.\arabic{subsection}}
Online Appendix~\ref{app:proofs} proves all main-text propositions. Online Appendix~\ref{app:directions} interprets directional mean dependence, Online Appendix~\ref{app:computable} derives computable representations, Online Appendix~\ref{app:binary} works out the binary-instrument case, Online Appendix~\ref{app:feasible} characterizes the feasible conditional-mean region, Online Appendix~\ref{app:inference} discusses implementation and inference, and Online Appendix~\ref{app:literature-comparison} provides the detailed literature comparison. A complete reference list for the supplement appears after its tables.

\section{Proofs}
\label{app:proofs}

\begin{proof}[Proof of Proposition~\ref{prop:liv}]
Assumptions~\ref{ass:sel} and \ref{ass:index} imply $V\mid P=p\sim U[0,1]$ and
\[
H_1(p)=\int_0^p m_1(v,p)\,dv,
\qquad
H_0(p)=\int_p^1 m_0(v,p)\,dv.
\]
The continuity and domination conditions in Assumption~\ref{ass:reg} justify Leibniz's rule and differentiation under the integral sign. Hence \eqref{eq:h1p} and \eqref{eq:h0p} hold almost everywhere. Since $\E[Y\mid P=p]=H_1(p)+H_0(p)$, adding the two derivatives yields \eqref{eq:liv-decomp}.
\end{proof}

\begin{proof}[Proof of Proposition~\ref{prop:mte}]
Proposition~\ref{prop:liv} gives
\begin{align*}
H_1'(p)-m_1(p,p)
&=\int_0^p\partial_p m_1(v,p)\,dv,\\
H_0'(p)+m_0(p,p)
&=\int_p^1\partial_p m_0(v,p)\,dv.
\end{align*}
Both integrals have sign $s_p$. For $s_p=+1$, $m_1(p,p)\leq H_1'(p)$ and $m_0(p,p)\geq-H_0'(p)$; for $s_p=-1$, both inequalities reverse. Intersecting with bounded support and subtracting the untreated interval from the treated interval proves \eqref{eq:mtebound-general}.
\end{proof}

\begin{proof}[Proof of Proposition~\ref{prop:ate}]
By Assumptions~\ref{ass:sel} and \ref{ass:index}, $V\ind P$ and
\[
\ATE=\int_0^1\int_0^1\{m_1(v,p)-m_0(v,p)\}\,dF_P(p)\,dv.
\]
Fix $v$. If $s_p=+1$, then $m_1(v,p)\leq m_1(v,v)$ for $p\leq v$, while $m_0(v,p)\geq m_0(v,v)$ for $p\geq v$. Combining these inequalities with bounded support and Proposition~\ref{prop:mte} gives
\begin{align*}
\E[Y_1-Y_0\mid V=v]
\leq{}&F_P(v)\{U_1^+(v)-\yl\}\\
&+\{1-F_P(v)\}\{\yu-L_0^+(v)\}.
\end{align*}
If $s_p=-1$, both monotonicity comparisons reverse, so
\begin{align*}
\E[Y_1-Y_0\mid V=v]
\geq{}&F_P(v)\{L_1^-(v)-\yu\}\\
&+\{1-F_P(v)\}\{\yl-U_0^-(v)\}.
\end{align*}
Assumption~\ref{ass:csupp} makes the diagonal bounds available at every $v\in[0,1]$. Integrating over the latent-resistance distribution proves \eqref{eq:atebound-general}; bounded outcome support supplies the opposite endpoint.
\end{proof}

\begin{proof}[Proof of Proposition~\ref{prop:disc-ate}]
For adjacent support points,
\begin{align*}
H_1(p_{k+1})-H_1(p_k)
={}&\int_0^{p_k}\{m_1(v,p_{k+1})-m_1(v,p_k)\}\,dv\\
&+\Delta p_kA_{1k},\\
H_0(p_k)-H_0(p_{k+1})
={}&\Delta p_kA_{0k}\\
&+\int_{p_{k+1}}^1m_0(v,p_k)\,dv\\
&-\int_{p_{k+1}}^1m_0(v,p_{k+1})\,dv.
\end{align*}
Known-direction conditional MIV implies
\[
s_p\{R_{1k}-A_{1k}\}\geq0,
\qquad
s_p\{A_{0k}-R_{0k}\}\geq0,
\]
which is equivalent to \eqref{eq:disc-local-general}.

Suppose first that $s_p=+1$. Then $A_{1k}\leq R_{1k}$ and $A_{0k}\geq R_{0k}$. If $s_v=+1$, monotonicity in $v$ implies
\begin{align*}
m_1(v,p_{k+1})&\leq A_{1k}\quad(v\leq p_k),\\
m_0(v,p_k)&\geq A_{0k}\quad(v\geq p_{k+1}).
\end{align*}
Conditional MIV then extends the first inequality to $p_\ell\leq p_{k+1}$ and the second to $p_\ell\geq p_k$, generating $\mathcal K_1^{++}$ and $\mathcal K_0^{++}$. If $s_v=-1$, the same average inequalities apply instead for $v\geq p_{k+1}$ in the treated equation and $v\leq p_k$ in the untreated equation, generating $\mathcal K_1^{+-}$ and $\mathcal K_0^{+-}$.

If $s_p=-1$, then $A_{1k}\geq R_{1k}$ and $A_{0k}\leq R_{0k}$. When $s_v=+1$,
\begin{align*}
m_1(v,p_{k+1})&\geq A_{1k}\quad(v\geq p_{k+1}),\\
m_0(v,p_k)&\leq A_{0k}\quad(v\leq p_k).
\end{align*}
Because the response surfaces now decrease in $p$, these inequalities extend respectively to $p_\ell\leq p_{k+1}$ and $p_\ell\geq p_k$, generating $\mathcal K_1^{-+}=\mathcal K_1^{+-}$ and $\mathcal K_0^{-+}=\mathcal K_0^{+-}$. When $s_v=-1$, the treated inequality applies for $v\leq p_k$ and the untreated inequality for $v\geq p_{k+1}$, generating $\mathcal K_d^{--}=\mathcal K_d^{++}$. Taking the tightest applicable inequality across $k$, intersecting with $[\yl,\yu]$, and averaging over $P$ yields the envelopes and \eqref{eq:disc-ate-general}.
\end{proof}

\begin{proof}[Proof of Proposition~\ref{prop:disc-level}]
The true response surfaces satisfy every restriction defining $\mathcal M_D(\mathcal O_D;s_p,s_v)$, so their value of $Q_D$ lies between $L_D^L(s_p,s_v)$ and $U_D^L(s_p,s_v)$. Every element of $\mathcal M_D(\mathcal O_D;s_p,s_v)$ also satisfies the pointwise envelopes in Proposition~\ref{prop:disc-ate}; hence every attainable value of $Q_D$ lies in the corresponding analytical interval.
\end{proof}

\section{Interpretation of directional mean dependence}
\label{app:directions}
Following Lehmann (1966), $s_v=+1$ is mean positive regression dependence: $v\mapsto\E[Y_d\mid V=v,P=p]$ is weakly increasing. The case $s_v=-1$ is its negative counterpart. These conditional mean-order restrictions are weaker than corresponding first-order stochastic-dominance assumptions. They order latent resistance types rather than observed treatment groups and parallel the logic of monotone treatment selection and monotone confounding \citep{ManskiPepper2000,VanderWeeleJiangChiba2014}. Neither direction follows from the latent-index model; the appropriate sign must come from the economic interpretation of resistance.

\section{Computable representations}
\label{app:computable}
\begin{proposition}[Computable continuous representations]
\label{prop:computable}
For $s_p=+1$,
\begin{equation}
\overline{\ATE}^{+}
=\E\left[\int_P^1\{U_1^+(v)-\yl\}\,dv
+\int_0^P\{\yu-L_0^+(v)\}\,dv\right].
\label{eq:computable-plus}
\end{equation}
For $s_p=-1$,
\begin{equation}
\underline{\ATE}^{-}
=\E\left[\int_P^1\{L_1^-(v)-\yu\}\,dv
+\int_0^P\{\yl-U_0^-(v)\}\,dv\right].
\label{eq:computable-minus}
\end{equation}
For $s_p=+1$, suppose $H_1'(p)\leq\yu$ and $-H_0'(p)\geq\yl$ almost everywhere. For $s_p=-1$, suppose $H_1'(p)\geq\yl$ and $-H_0'(p)\leq\yu$ almost everywhere. Under the relevant condition, support truncations are inactive. Writing $H_1(1)$ and $H_0(0)$ for the corresponding boundary limits,
\begin{align}
\overline{\ATE}^{+}
={}&H_1(1)-H_0(0)-\E[YD]+\E[Y(1-D)]\nonumber\\
&-\yl\{1-\E[P]\}+\yu\E[P],
\label{eq:closed-plus}\\
\underline{\ATE}^{-}
={}&H_1(1)-H_0(0)-\E[YD]+\E[Y(1-D)]\nonumber\\
&-\yu\{1-\E[P]\}+\yl\E[P].
\label{eq:closed-minus}
\end{align}
\end{proposition}

\begin{proof}
For $s_p=+1$, apply Fubini's theorem to \eqref{eq:ate-upper-general}:
\[
\int_0^1F_P(v)\{U_1^+(v)-\yl\}\,dv
=\E\left[\int_P^1\{U_1^+(v)-\yl\}\,dv\right],
\]
and analogously for the second term, proving \eqref{eq:computable-plus}. The same argument applied to \eqref{eq:ate-lower-general} proves \eqref{eq:computable-minus}.

When truncations are inactive, $U_1^+=L_1^-=H_1'$ and $L_0^+=U_0^-=-H_0'$. Therefore,
\begin{align*}
\int_P^1H_1'(v)\,dv&=H_1(1)-H_1(P),\\
\int_0^PH_0'(v)\,dv&=H_0(P)-H_0(0).
\end{align*}
The law of iterated expectations gives
\begin{align*}
\E[H_1(P)]&=\E[YD],\\
\E[H_0(P)]&=\E[Y(1-D)].
\end{align*}
Substitution into \eqref{eq:computable-plus} and \eqref{eq:computable-minus} yields \eqref{eq:closed-plus} and \eqref{eq:closed-minus}.
\end{proof}

For discrete instruments, set $q_0=0$, $q_j=p_j$ for $j=1,\ldots,K$, and $q_{K+1}=1$. Every directional envelope is constant almost everywhere on each interval $(q_j,q_{j+1})$. Choose any $v_j\in(q_j,q_{j+1})$. Then
\begin{align}
\overline{\ATE}^{+,s_v}_D
={}&\sum_{\ell=1}^K\pi_\ell\sum_{j=0}^K(q_{j+1}-q_j)\nonumber\\
&\quad\times\{\overline m_1^{+,s_v}(v_j,p_\ell)
-\underline m_0^{+,s_v}(v_j,p_\ell)\},
\label{eq:disc-finite-upper}\\
\underline{\ATE}^{-,s_v}_D
={}&\sum_{\ell=1}^K\pi_\ell\sum_{j=0}^K(q_{j+1}-q_j)\nonumber\\
&\quad\times\{\underline m_1^{-,s_v}(v_j,p_\ell)
-\overline m_0^{-,s_v}(v_j,p_\ell)\}.
\label{eq:disc-finite-lower}
\end{align}
Thus the discrete bounds require only the support points, cell probabilities, adjacent differences, and outcome-support endpoints; no numerical integration is needed.

\section{Binary-instrument illustration}
\label{app:binary}
Suppose the propensity score takes only two values,
\[
\mathcal P=\{p_L,p_H\},
\qquad 0<p_L<p_H<1,
\]
with probabilities $\pi_L$ and $\pi_H$. There is only one adjacent comparison, so write
\begin{align*}
R_1&=\frac{H_1(p_H)-H_1(p_L)}{p_H-p_L},\\
R_0&=\frac{H_0(p_L)-H_0(p_H)}{p_H-p_L}.
\end{align*}
The corresponding local averages are
\begin{align*}
A_1&=\frac{1}{p_H-p_L}\int_{p_L}^{p_H}m_1(v,p_H)\,dv,\\
A_0&=\frac{1}{p_H-p_L}\int_{p_L}^{p_H}m_0(v,p_L)\,dv.
\end{align*}
Equation~\eqref{eq:disc-local-general} becomes
\[
s_p(A_1-R_1)\leq0,
\qquad
s_p(A_0-R_0)\geq0.
\]
Thus $R_1$ bounds the treated local average and $R_0$ bounds the untreated local average; $s_p$ determines the direction of both inequalities.

With only one adjacent pair, every nonempty index set in Proposition~\ref{prop:disc-ate} equals $\{1\}$. The sets therefore reduce to simple resistance regions. For $(s_p,s_v)=(+,+)$,
\begin{align*}
\mathcal K_1^{++}(v,p_\ell)&=\{1\}
\quad\Longleftrightarrow\quad v\leq p_L,\\
\mathcal K_0^{++}(v,p_\ell)&=\{1\}
\quad\Longleftrightarrow\quad v\geq p_H,
\end{align*}
for either $p_\ell\in\{p_L,p_H\}$. Hence
\begin{align*}
\overline m_1^{+,+}(v,p_\ell)
&=\begin{cases}
\min\{\yu,R_1\},&v\leq p_L,\\
\yu,&v>p_L,
\end{cases}\\
\underline m_0^{+,+}(v,p_\ell)
&=\begin{cases}
\yl,&v<p_H,\\
\max\{\yl,R_0\},&v\geq p_H.
\end{cases}
\end{align*}
The envelopes do not depend on $p_\ell$, so the weights $\pi_L$ and $\pi_H$ sum to one and disappear from the endpoint. The resulting upper bound is
\begin{align}
\overline{\ATE}^{+,+}_D
={}&p_L\{\min(\yu,R_1)-\yl\}\nonumber\\
&+(p_H-p_L)(\yu-\yl)\nonumber\\
&+(1-p_H)\{\yu-\max(\yl,R_0)\}.
\label{eq:binary-plus-plus}
\end{align}
Relative to the worst-case upper endpoint $\yu-\yl$, the tightening is
\begin{align}
(\yu-\yl)-\overline{\ATE}^{+,+}_D
={}&p_L\{\yu-\min(\yu,R_1)\}\nonumber\\
&+(1-p_H)\{\max(\yl,R_0)-\yl\}.
\label{eq:binary-tightening}
\end{align}
Thus the gain is the sum of the tightening over the low-resistance and high-resistance regions. It is zero exactly when both terms on the right-hand side vanish.

This formula makes the transport argument transparent. The treated comparison tightens the region below $p_L$, the untreated comparison tightens it above $p_H$, and no local information reaches the middle interval $(p_L,p_H)$ beyond outcome support.

The other three sign combinations follow from the same single comparison. When $(s_p,s_v)=(+,-)$, resistance monotonicity transports the treated bound above $p_H$ and the untreated bound below $p_L$:
\begin{align}
\overline{\ATE}^{+,-}_D
={}&p_L\{\yu-\max(\yl,R_0)\}\nonumber\\
&+(p_H-p_L)(\yu-\yl)\nonumber\\
&+(1-p_H)\{\min(\yu,R_1)-\yl\}.
\label{eq:binary-plus-minus}
\end{align}
When $s_p=-1$, $R_1$ becomes a lower bound on the treated local average and $R_0$ an upper bound on the untreated local average. Therefore,
\begin{align}
\underline{\ATE}^{-,+}_D
={}&p_L\{\yl-\min(\yu,R_0)\}\nonumber\\
&+(p_H-p_L)(\yl-\yu)\nonumber\\
&+(1-p_H)\{\max(\yl,R_1)-\yu\},
\label{eq:binary-minus-plus}\\
\underline{\ATE}^{-,-}_D
={}&p_L\{\max(\yl,R_1)-\yu\}\nonumber\\
&+(p_H-p_L)(\yl-\yu)\nonumber\\
&+(1-p_H)\{\yl-\min(\yu,R_0)\}.
\label{eq:binary-minus-minus}
\end{align}
If the binary instrument is valid for potential outcomes, $m_d(v,p_L)=m_d(v,p_H)=m_d(v)$. The adjacent differences then equal the treated and untreated complier means. Pointwise monotonicity in $v$ implies the corresponding mean-dominance ordering across principal strata used by \citet{ChenFloresFloresLagunes2018JHR}. Their restriction orders stratum averages, whereas ours orders the response surface pointwise. Under outcome dependence, conditional monotonicity in $p$ is still needed to sign the contamination in $R_1$ and $R_0$.

\subsection{SNAP policy-rule benchmark}
Section 4.4 of \citet{KreiderPepperGundersenJolliffe2012} uses CPS variation in simplified semiannual reporting and car exemptions as conventional instruments for SNAP receipt. Their main analysis studies selection and participation misreporting through MTS--MIV--MTR bounds; the state-policy IV exercise is a sensitivity analysis. They caution that state rules may be chosen partly in response to local food insecurity, so mean independence of the latent outcome may fail.

This is the departure considered here. Let $D$ denote SNAP receipt and let $Z$ be a rule that raises participation, with $p_H>p_L$. If $Y$ is food security and higher-propensity states have weakly higher potential food security within every resistance type, then $s_p=+1$; if $Y$ is food insecurity, the same economic ordering corresponds to $s_p=-1$. The binary formulas then show which ATE endpoint tightens relative to $[\yl-\yu,\yu-\yl]$; equation~\eqref{eq:binary-tightening} isolates the gain for the increasing--increasing case.

The example separates three requirements. First, $V\ind Z$ rules out changes in the population distribution of enrollment resistance across policy regimes. Second, index sufficiency requires policy regimes generating the same propensity score to have the same conditional mean potential outcomes. Third, the rule may be associated with other state conditions, but it cannot itself affect food security outside SNAP participation. Thus the model relaxes outcome independence without making the state-policy instrument valid by construction.

The four cases are summarized by two rules. First, $s_p=+1$ yields an upper ATE endpoint, whereas $s_p=-1$ yields a lower endpoint. Second, $s_v$ determines whether the treated bound applies below $p_L$ or above $p_H$; the untreated bound applies on the opposite side. The middle interval remains at the support bound in every case.

\section{Conditional-mean feasible ATE region}
\label{app:feasible}
For the continuous model, let $\mathcal O=(H_1,H_0,F_P)$ collect the observable mean functions and propensity-score distribution. Define $\mathcal M(\mathcal O)$ as the class of measurable response-surface pairs $(m_0,m_1)$ satisfying Assumptions~\ref{ass:sup}, \ref{ass:reg}, and \ref{ass:miv}, and reproducing the observable level equations
\[
H_1(p)=\int_0^p m_1(v,p)\,dv,
\qquad
H_0(p)=\int_p^1 m_0(v,p)\,dv
\]
for every $p$ in the support of $P$. Index sufficiency gives each $m_d(v,p)$ its structural interpretation. For
\begin{equation}
Q(m)=\int_0^1\int_0^1
\{m_1(v,p)-m_0(v,p)\}\,dF_P(p)\,dv,
\label{eq:feasibleQ}
\end{equation}
define the attainable set $\mathcal V_{\rm mean}(\mathcal O)=\{Q(m):m\in\mathcal M(\mathcal O)\}$. If $\mathcal M(\mathcal O)$ is nonempty, it is convex and $Q$ is linear; hence the closure of the attainable set is the interval
\begin{equation}
\overline{\mathcal V_{\rm mean}(\mathcal O)}
=\left[
\inf_{m\in\mathcal M(\mathcal O)}Q(m),
\sup_{m\in\mathcal M(\mathcal O)}Q(m)
\right].
\label{eq:feasibleLP}
\end{equation}
The analytical endpoint in Proposition~\ref{prop:ate} is an outer bound on \eqref{eq:feasibleLP}. Pointwise diagonal endpoints need not be jointly attainable because the level equations restrict the entire response surface. Establishing sharpness for a full latent distribution would additionally require constructing potential-outcome distributions that attain every value in \eqref{eq:feasibleLP}; we do not claim that result.

\section{Implementation and inference}
\label{app:inference}
The continuous endpoint is a plug-in functional of nonparametric estimates of $H_1'$, $H_0'$, and $F_P$ with nondifferentiable min--max maps. The discrete analytical endpoint replaces derivative estimation by cell means and adjacent differences, but retains finite min--max operations. The level-enhanced refinement can be approximated by linear programming after discretizing the resistance support. For a nonempty finite vector $x$, define the weighted smooth operators
\[
\operatorname{smax}_{\kappa}(x)=\frac{\sum_jx_j e^{\kappa x_j}}{\sum_j e^{\kappa x_j}},
\qquad\operatorname{smin}_{\kappa}(x)=\operatorname{smax}_{-\kappa}(x).
\]
Because $\operatorname{smin}_{\kappa}\geq\min$ and $\operatorname{smax}_{\kappa}\leq\max$, replacing a minimum that defines an upper endpoint by $\operatorname{smin}_{\kappa}$ weakly raises that endpoint, while replacing a maximum that defines a lower endpoint by $\operatorname{smax}_{\kappa}$ weakly lowers it. Hence the smoothed interval remains an outer region for fixed $\kappa$. These operators provide a smooth plug-in approximation. Formal bootstrap validity, including uniform inference with estimated derivatives, is not established here.

\section{Comparison with the imperfect-IV literature}
\label{app:literature-comparison}
This appendix separates two comparisons. The symbolic ATE comparison concerns the continuous CMIV outer region; the discrete bound is reported separately in the main text. Online Appendix~\ref{app:assumption-comparison} compares maintained structures, sources of instrument invalidity, and identified objects. Online Appendix~\ref{app:ate-comparison} then places only ATE regions in a common symbolic language and establishes when the resulting intervals overlap or are nested.

\subsection{Assumptions, instrumental variation, and causal objects}
\label{app:assumption-comparison}
\begin{table*}[!p]
\centering\scriptsize
\caption{Comparison of imperfect-IV and MTE bounds}
\label{tab:literature}
\begin{tabular}{p{2.6cm}p{2.5cm}p{3.1cm}p{2.4cm}p{3.5cm}}
\toprule
Study & Maintained IV structure & Relaxation/replacement & Instrument variation & Bound or identified object \\
\midrule
\citet{ImbensAngrist1994} & Joint IV independence and monotone treatment selection & Valid-IV benchmark & Binary or ordered multivalued instrument & Point identification of LATEs and weighted adjacent LATEs \\
\citet{HeckmanVytlacil2005} & Scalar latent index and IV independence & Common-MTE benchmark & Continuous propensity-score variation & LIV identifies $MTE(v)$; policy parameters are weighted MTE averages \\
Manski and Pepper (2000, 2009) & Response-function framework & Marginal MIV, optionally MTR/MTS & Ordered discrete or continuous instrument & Sharp response-mean envelopes; treatment-effect outer bounds; inference for MIV bounds \\
\citet{ConleyHansenRossi2012} & Parametric linear IV & Exclusion may fail through a direct effect & One or multiple instruments & Frequentist and Bayesian sensitivity procedures \\
\citet{NevoRosen2012} & Parametric linear imperfect-IV model & Same-sign and less-endogenous restrictions & Scalar or multiple instruments & Bounds for structural coefficients; estimation and inference \\
\citet{BanKedagni2022} & Treatment-specific support; discrete treatment; ordered scalar imperfect IV & SDC; threshold MTS--MIV is sufficient; LEI and MTR tighten & Discrete, continuous, or mixed scalar $Z$ & Nonparametric sets for means and ATEs in intersection-bound form \\
\citet{FloresFloresLagunes2013} & Binary treatment/IV, random assignment, monotonicity, principal strata & Exclusion may fail; mean-monotonicity and mediation & Binary IV & LATE bounds without bounded outcome support \\
\citet{ChenFloresFloresLagunes2018JHR} & Binary treatment/IV, random assignment, monotonicity, principal strata & Treatment monotonicity and mean dominance across subpopulations & Binary IV & Nonparametric ATE and ATT bounds \\
K\'edagni (2023) & Confounded response types with proxy/additional imperfect-IV information & Mixture restrictions and moment inequalities & Discrete-group main setup & LATE and complier-distribution partial identification \\
Masten and Poirier (2021) & Potentially falsified linear IV & Falsification-frontier relaxations & Multiple instruments & Falsification-adaptive coefficient sets \\
\citet{MogstadSantosTorgovitsky2018} & Common $MTE(v)$ and weighted-average moments & Extrapolation with optional shape/parametric restrictions & IV-like moments & Bounds and inference for policy parameters \\
\citet{MourifieWan2025} & Invalid-IV generalized MTE and desegregated MTE & Vine-copula validity and monotone-IV layers & General propensity-score variation & Sharp MTE and policy-parameter sets; set estimation \\
\citet{KreiderPepperGundersenJolliffe2012} & SNAP with endogenous and misreported participation & MTS, MIV, MTR, classification-error restrictions, and conventional-IV sensitivity analysis & Binary state-policy instruments in CPS sensitivity analysis & ATE bounds for SNAP effects on child health \\
This note & No direct outcome effect, $V\ind Z$, scalar index, and index sufficiency & Outcome independence replaced by known-direction conditional MIV; known-direction mean dependence in $V$ for discrete extrapolation & Continuous or ordered finite-support $P(Z)$ & Directional continuous diagonal-MTE and ATE outer bounds; four directional discrete ATE bounds \\
\bottomrule
\end{tabular}
\end{table*}

The ``instrument variation'' column concerns the variation admitted by each theoretical framework, not only the coding used in an empirical illustration. In particular, Ban--K\'edagni allow a scalar imperfect instrument with discrete, continuous, or mixed support. Their treatment is discrete, while ``binarized MTS--MIV'' refers to threshold indicators $\mathbf 1\{D\geq j\}$ and $\mathbf 1\{Z\geq z\}$ used to establish that MTS--MIV imply their same-direction-correlation restriction. It does not restrict $Z$ itself to be binary \citep{BanKedagni2022}.

\subsection{Symbolic comparison of ATE regions}
\label{app:ate-comparison}
Let $\mathbb P$ denote the observed law and let
\begin{equation}
Q_j(m)=\int\{m_1(u)-m_0(u)\}\,d\mu_j(u)
\end{equation}
be the ATE written using the indices of model $j$. For a model class $\Theta^j(\mathbb P)$, define
\begin{align}
\mathcal I^j&=[L^j,U^j],
\nonumber\\
L^j&=\inf_{m\in\Theta^j(\mathbb P)}Q_j(m),
\qquad
U^j=\sup_{m\in\Theta^j(\mathbb P)}Q_j(m).
\label{eq:genericset}
\end{align}
Thus each $L^j$ and $U^j$ below is an explicitly defined optimization over the restrictions displayed in the corresponding row. The cited papers supply the model classes and identified-set characterizations. The final column reports algebraic comparisons derived in this appendix; these overlap and nesting statements are not claims attributed to the cited studies. Write $\Delta_y=\yu-\yl$. Our directional continuous outer region is
\begin{equation}
\mathcal I^{CMIV}_{out}(s_p)=
\begin{cases}
[-\Delta_y,\overline{\ATE}^{+}],&s_p=+1,\\
[\underline{\ATE}^{-},\Delta_y],&s_p=-1,
\end{cases}
\label{eq:ourregionB}
\end{equation}
with width $\overline{\ATE}^{+}+\Delta_y$ in the increasing case and $\Delta_y-\underline{\ATE}^{-}$ in the decreasing case.
\begin{table*}[!p]
\centering\scriptsize
\caption{Symbolic ATE widths and relations to the CMIV outer region}
\label{tab:atecompare}
\begin{tabular}{p{2.35cm}p{5.0cm}p{2.55cm}p{4.6cm}}
\toprule
Approach & Explicit region or defining optimization & Width & Algebraic relation to our outer region \\
\midrule
Outcome support & $\mathcal I^{SUP}=[-\Delta_y,\Delta_y]$ & $2\Delta_y$ & Contains our CMIV outer interval. \\
Marginal MIV (Manski and Pepper, 2000, 2009) & Arm-specific MIV envelopes integrate to $[\underline\mu_d^{MIV},\overline\mu_d^{MIV}]$; subtraction gives the ATE outer interval $[\underline\mu_1^{MIV}-\overline\mu_0^{MIV},\overline\mu_1^{MIV}-\underline\mu_0^{MIV}]$. & Sum of the two arm-envelope widths & No general inclusion; armwise sharpness does not alone establish joint ATE sharpness. \\
MIV plus MTR (Manski and Pepper, 2000, 2009) & $\Theta^{MIV+MTR}=\Theta^{MIV}\cap\{Y_1\geq Y_0\}$; optimize the ATE functional over this class. & $U^{MIV+MTR}-L^{MIV+MTR}$ & Nested in marginal MIV, but not generally nested with CMIV. \\
Chen--Flores--Flores-Lagunes \citep{ChenFloresFloresLagunes2018JHR} & Binary-IV ATE region from principal-stratum moments, treatment monotonicity, and mean dominance. & Model-specific endpoint difference & In the valid binary submodel, our pointwise resistance ordering implies the corresponding stratum-mean ordering. \\
Ban--K\'edagni \citep{BanKedagni2022} & $\Theta^{BK}$ imposes treatment-specific support and SDC, optionally LEI/MTR; $\mathcal I^{BK}=[L^{BK},U^{BK}]$ has intersection-bound form. & $U^{BK}-L^{BK}$ & No inclusion: SDC and resistance-specific CMIV are nonnested. \\
Mogstad--Santos--Torgovitsky \citep{MogstadSantosTorgovitsky2018} & For ATE weight one, optimize $\int_0^1m(v)dv$ over common-MTE functions matching identified IV-like moments and chosen shape restrictions. & $U^{MST}_{ATE}-L^{MST}_{ATE}$ & No inclusion: common $MTE(v)$ versus our $\tau(v,p)$. \\
Mourifi\'e--Wan \citep{MourifieWan2025} & For a selected vine-copula validity layer and ATE target, optimize the policy functional over that layer. & $U^{MW}_{\ell,ATE}-L^{MW}_{\ell,ATE}$ & Their framework is more general; we do not establish nesting with any particular published validity layer. \\
This note & $\mathcal I^{CMIV}_{out}(s_p)$ in \eqref{eq:ourregionB}; the closure of the continuous conditional-mean feasible region is \eqref{eq:feasibleLP}. The discrete level-enhanced region additionally imposes all observed level equations. & $\overline{\ATE}^{+}+\Delta_y$ if $s_p=+1$; $\Delta_y-\underline{\ATE}^{-}$ if $s_p=-1$ & Directional continuous bounds from $H_1'$, $H_0'$, and $F_P$; finite-sum discrete bounds in \eqref{eq:disc-finite-upper}--\eqref{eq:disc-finite-lower}; the level-enhanced discrete region is weakly tighter. \\
\bottomrule
\end{tabular}
\end{table*}

For intervals $\mathcal I^a=[L^a,U^a]$ and $\mathcal I^b=[L^b,U^b]$,
\begin{align}
\mathcal I^a\cap\mathcal I^b\neq\varnothing
&\Longleftrightarrow \max\{L^a,L^b\}\leq\min\{U^a,U^b\},\\
\mathcal I^a\subseteq\mathcal I^b
&\Longleftrightarrow L^a\geq L^b\ \text{and}\ U^a\leq U^b.
\end{align}
Accordingly, an alternative region $\mathcal I^j$ overlaps ours if and only if
\[
\max\{L^j,L^{CMIV}(s_p)\}\leq
\min\{U^j,U^{CMIV}(s_p)\},
\]
where $[L^{CMIV}(s_p),U^{CMIV}(s_p)]=\mathcal I^{CMIV}_{out}(s_p)$.
Only genuinely nested model classes imply width rankings. MIV plus MTR is nested within marginal MIV. Our continuous conditional-mean feasible region is contained in the corresponding analytical outer region, and the discrete level-enhanced region is contained in the analytical discrete region. No other nesting claim is made here.

\clearpage
\section*{References for the Online Appendix}
\begin{description}\small\sloppy
\item[] Ban, K., K\'edagni, D., 2022. Nonparametric bounds on treatment effects with imperfect instruments. The Econometrics Journal 25, 477--493. doi:10.1093/ectj/utab033.
\item[] Card, D., 1995. Using geographic variation in college proximity to estimate the return to schooling, in: Christofides, L.N., Grant, E.K., Swidinsky, R. (Eds.), Aspects of Labour Market Behaviour: Essays in Honour of John Vanderkamp. University of Toronto Press, Toronto, pp. 201--222.
\item[] Carneiro, P., Heckman, J.J., Vytlacil, E.J., 2011. Estimating marginal returns to education. American Economic Review 101, 2754--2781. doi:10.1257/aer.101.6.2754.
\item[] Chen, X., Flores, C.A., Flores-Lagunes, A., 2018. Going beyond LATE: Bounding average treatment effects of Job Corps training. Journal of Human Resources 53, 1050--1099. doi:10.3368/jhr.53.4.1015-7483R1.
\item[] Conley, T.G., Hansen, C.B., Rossi, P.E., 2012. Plausibly exogenous. Review of Economics and Statistics 94, 260--272. doi:10.1162/REST\_a\_00139.
\item[] Flores, C.A., Flores-Lagunes, A., 2013. Partial identification of local average treatment effects with an invalid instrument. Journal of Business \& Economic Statistics 31, 534--545. doi:10.1080/07350015.2013.822760.
\item[] Heckman, J.J., Vytlacil, E., 2005. Structural equations, treatment effects, and econometric policy evaluation. Econometrica 73, 669--738. doi:10.1111/j.1468-0262.2005.00594.x.
\item[] Imbens, G.W., Angrist, J.D., 1994. Identification and estimation of local average treatment effects. Econometrica 62, 467--475. doi:10.2307/2951620.
\item[] Jiang, Z., Chiba, Y., VanderWeele, T.J., 2014. Monotone confounding, monotone treatment selection and monotone treatment response. Journal of Causal Inference 2, 1--12. doi:10.1515/jci-2012-0006.
\item[] K\'edagni, D., 2023. Identifying treatment effects in the presence of confounded types. Journal of Econometrics 234, 479--511. doi:10.1016/j.jeconom.2021.01.012.
\item[] Lehmann, E.L., 1966. Some concepts of dependence. The Annals of Mathematical Statistics 37, 1137--1153. doi:10.1214/aoms/1177699260.
\item[] Kreider, B., Pepper, J.V., Gundersen, C., Jolliffe, D., 2012. Identifying the effects of SNAP (Food Stamps) on child health outcomes when participation is endogenous and misreported. Journal of the American Statistical Association 107, 958--975. doi:10.1080/01621459.2012.682828.
\item[] Manski, C.F., Pepper, J.V., 2000. Monotone instrumental variables: With an application to the returns to schooling. Econometrica 68, 997--1010. doi:10.1111/1468-0262.t01-1-00144a.
\item[] Manski, C.F., Pepper, J.V., 2009. More on monotone instrumental variables. The Econometrics Journal 12, S200--S216. doi:10.1111/j.1368-423X.2008.00262.x.
\item[] Masten, M.A., Poirier, A., 2021. Salvaging falsified instrumental variable models. Econometrica 89, 1449--1469. doi:10.3982/ECTA17969.
\item[] Mogstad, M., Santos, A., Torgovitsky, A., 2018. Using instrumental variables for inference about policy relevant treatment parameters. Econometrica 86, 1589--1619. doi:10.3982/ECTA15463.
\item[] Mourifi\'e, I., Wan, Y., 2025. Layered policy analysis in program evaluation using the marginal treatment effect. Journal of Econometrics 251, 106060. doi:10.1016/j.jeconom.2025.106060.
\item[] Nevo, A., Rosen, A.M., 2012. Identification with imperfect instruments. Review of Economics and Statistics 94, 659--671. doi:10.1162/REST\_a\_00171.
\end{description}
\end{document}